\documentclass[5p,times]{elsarticle}

\usepackage{amsmath,amssymb,amsfonts}
\usepackage{amsthm}
\usepackage{booktabs}
\usepackage{textcomp}
\usepackage{url}
\usepackage[ruled,vlined,linesnumbered]{algorithm2e}

\usepackage{microtype}
\theoremstyle{plain}
\newtheorem{theorem}{Theorem}

\theoremstyle{definition}
\newtheorem{definition}{Definition}

\theoremstyle{remark}
\newtheorem{remark}{Remark}

\makeatletter
\def\ps@pprintTitle{%
  \let\@oddhead\@empty \let\@evenhead\@empty
  \def\@oddfoot{}\let\@evenfoot\@oddfoot}
\makeatother

\begin{document}

\begin{frontmatter}

\title{A Stackelberg Incentive Mechanism for Sustaining Participation in
Federated Learning Across Heterogeneous Edge Nodes in Smart Cities}

\author[ensias]{Mohammed El Hanjri\corref{cor1}}
\cortext[cor1]{Corresponding author.}

\author[ensias]{Abdellatif Kobbane}

\author[timadie]{Hamidou Tembine}

\affiliation[ensias]{organization={ENSIAS, Mohammed V University in Rabat},
            country={Morocco}}

\affiliation[timadie]{organization={TIMADIE},
            country={Mali}}

\makeatletter
\g@addto@macro\elsaddress{\upshape
  mohammed.elhanjri@um5r.ac.ma,
  abdellatif.kobbane@ensias.um5.ac.ma,
  tembine@ieee.org\par}
\makeatother

\begin{abstract}
Federated learning (FL) trains a shared model across heterogeneous, resource-constrained edge devices without collecting their data, but rests on voluntary participation: local training consumes the energy and computation budget of each device. We study this in a smart-city water metering deployment with heterogeneous training costs, where a utility provider at a multi-access edge computing (MEC) server trains Long Short-Term Memory demand forecasters on the meters themselves, consumption records never leaving the premises. Because Federated Averaging accuracy depends on how many meters train and on the effort they invest, uncompensated partial participation degrades it. We design a Stackelberg incentive mechanism and embed it into the FL training loop: the provider, as the leader, sets a reward rate governing the total payment; the smart meters, as followers, compete in a non-cooperative game by selecting the local accuracy goals that maximise their utilities. We derive in closed form the Nash equilibrium of the followers and the optimal reward rate of the leader, and establish the conditions under which it guarantees non-negative utilities, retains the cost-efficient meters, and tapers its spending as the model matures. On two years of records from a real deployment, it raises per-round participation from $20\%$ to $67\%$ of the fleet, and brings the global model to $87.5\%$ accuracy against $82.4\%$ for the best uncompensated baseline and $46.4\%$ for FedAvg, lowering the mean absolute error by $21\%$ and $59\%$. The equilibrium rate attains that accuracy with $33\%$ less budget than an over-rewarding policy.
\end{abstract}


\end{frontmatter}

\section{Introduction}
\label{sec:introduction}

Urban water networks are operated under tightening constraints. Population growth concentrated in cities, ageing distribution infrastructure and increasingly irregular rainfall regimes leave utility providers with progressively less slack between what they are able to supply and what their subscribers withdraw. Anticipating that withdrawal one day ahead is what allows pumping schedules to be planned, storage volumes to be sized, and anomalies such as leaks or bursts to be separated from ordinary demand peaks. Short-term load forecasting (STLF) of water consumption is, however, notoriously difficult at the household scale: the daily draw of a single subscriber depends on occupancy, season, appliance stock and habits, so the resulting series is at once noisy, non-stationary, and markedly different from one dwelling to the next \cite{kavya2023short, drogkoula2023comprehensive}.

Recurrent architectures, and long short-term memory (LSTM) networks in particular, are the standard answer to this class of signal: their gated state carries information across long lags without the multiplicative decay that limits plain recurrent units, and they have been applied extensively to demand series in smart-city settings \cite{nasser2020two, bezzar2022data}. Fitting them has traditionally meant shipping metering records to a central repository. High-resolution consumption traces are far from anonymous, since the timing and the volume of withdrawals expose occupancy patterns, daily routines and appliance use, and it is precisely this centralized collection that makes households and regulators reluctant to authorize large-scale deployments.

Federated learning (FL) removes that obstacle by leaving the records where they are produced \cite{kairouz2021advances, pandya2023federated}. Only parameter updates travel towards the aggregator, so the raw series never leaves the premises, and the exchanged volume is bounded by the size of the model rather than by the length of the history. The setting fits water metering closely, since the data are already fragmented across a large population of Internet of Things (IoT) enabled devices \cite{singh2022framework, jiang2020federated}. Such deployments occupy an edge--cloud continuum, from resource-constrained metering devices at the extreme edge, through MEC servers that orchestrate the aggregation, up to the cloud infrastructure of the utility provider; the nodes of that continuum differ widely in computation capability and in energy budget.

Despite these advantages, the practical deployment of FL for water consumption forecasting faces an often overlooked obstacle. The accuracy of the global model produced by the Federated Averaging (FedAvg) algorithm depends directly on the number of smart meters that take part in each training round and on the effort they invest in local training \cite{reguieg2023comparative}. Local training consumes computation, energy, and communication resources, and it exposes participants to a residual privacy risk. Without appropriate compensation, rational smart meter owners have no motivation to contribute, and the resulting voluntary partial participation reduces the diversity of the aggregated updates and degrades the quality of the global forecasting model. Designing an incentive mechanism that stimulates sustained and high-quality participation is therefore essential for FL-based forecasting systems \cite{khan2020federated, ali2023systematic}.

The framework proposed here, referred to as Stackelberg Incentivized Federated Learning (SI-FL), couples FL-based LSTM training for short-term water demand with a Stackelberg incentive mechanism. The utility provider, hosted at a Multi-access Edge Computing (MEC) server, acts as the leader of the game. In each communication round it announces a reward rate that controls the total payment budget distributed to the smart meters. They act as followers and engage in a non-cooperative game in which each one selects the local accuracy goal that maximizes its own net utility, defined as the received payment minus the local training cost. We derive the Nash equilibrium of the followers game in closed form, obtain the optimal reward rate of the leader in closed form as well, and show that the combined solution constitutes a Stackelberg equilibrium that simultaneously maximizes the provider profit and stimulates every profitable smart meter to train at its best effort. Full and stable participation directly translates into a more accurate FedAvg global model, which in turn improves the quality of the water demand forecasts delivered to the provider.

This paper makes three contributions. (1) We assemble an FL pipeline in which an LSTM demand forecaster is trained across a fleet of household smart meters, so that no consumption record ever leaves the premises where it is recorded; (2) We embed a Stackelberg game between the utility provider and the smart meters into the FL training loop, with a payment policy that rewards each smart meter proportionally to its contribution to the accuracy improvement of the global model; and (3) We solve the resulting game in closed form, obtaining the Nash equilibrium accuracy goals of the smart meters and the optimal reward rate of the provider, together with the conditions under which participation is profitable and a natural stopping rule for the training process.

The rest of this paper is organized as follows. Section \ref{sec:related} discusses related works with a focus on load forecasting, federated learning, and incentive mechanisms. Section \ref{sec:system} describes the system model and formulates the problem. Section \ref{sec:game} presents the design and the analysis of the Stackelberg incentive mechanism. Section \ref{sec:evaluation} reports the performance evaluation and the experimental results, and Section \ref{sec:conclusion} concludes the paper.

\section{Related Work}
\label{sec:related}

Data driven load forecasting for smart cities has been studied extensively, and recurrent models occupy a large share of that literature because consumption series combine strong periodicity with long-range dependence. The reported gains are nevertheless uneven across temporal resolutions. Marino et al. \cite{marino2016building} obtained a clear improvement with a sequence-to-sequence LSTM on minute-level building load, but the same architecture brought little benefit once the series was aggregated to an hourly step. Hyperparameter search driven by evolutionary algorithms has been proposed to close that gap \cite{almalaq2018evolutionary}; the configurations it returns, however, tend to be tied to the dataset on which the search was run, which limits their transfer to another population of subscribers.

A second line of work targets the dispersion of individual profiles rather than the architecture itself. Bouktif et al. \cite{bouktif2018optimal} report that predictors calibrated under controlled conditions lose accuracy once they are transferred to a different pool of consumers. Two opposite remedies have been explored: partitioning subscribers into groups of comparable behaviour so that each group becomes easier to fit \cite{stephen2015incorporating}, and, conversely, pooling series in order to enlarge the effective training set and limit overfitting \cite{shi2017deep}. Both operate on a single repository holding the history of every subscriber, which reintroduces the confidentiality exposure and the single point of failure that motivate the present work.

FL dispenses with that repository altogether. Since the formulation of Federated Averaging \cite{mcmahan2017communication}, the paradigm has been carried over to load forecasting and to a broad range of smart-city services \cite{kairouz2021advances, pandya2023federated}. An earlier study \cite{el2023federated} built an FL architecture for water consumption forecasting and quantified the network load it saves with respect to centralized training. The comparison reported in \cite{reguieg2023comparative} placed FedAvg next to Per-FedAvg on Dirichlet partitioned data and documented how sharply the shared model reacts to client heterogeneity. Countermeasures include coalition formation driven by the similarity of the model weights \cite{elhanjri2024coalition}, its extension to heterogeneous IoT fleets through opinion dynamics \cite{hanjri2026opinion} and, for non-trusted water distribution networks, the identification of malicious nodes during training \cite{kabbaj2023distfl}. Running the aggregation at the edge rather than in the cloud has attracted parallel attention, particularly in dense urban deployments \cite{singh2022framework, jiang2020federated, filali2020multi}. Furthermore, federated approaches have been applied to energy oriented problems that are structurally close to water forecasting, such as demand response optimization with privacy protection \cite{cheng2024demand} and energy management in smart micro-grids through federated deep reinforcement learning \cite{rezazadeh2022federated}. Hierarchical federated architectures have likewise been deployed in smart agricultural production systems for crop yield prediction \cite{abouaomar2025hierarchical}.

A rich body of literature investigates incentive mechanisms for federated learning through the lens of game theory. Comprehensive surveys \cite{gupta2023federated, ali2023systematic} classify existing designs into auction based, contract based, reputation based, and Stackelberg game based approaches, and identify sustained client participation as one of the main open challenges of practical FL deployments. Within the Stackelberg family, \cite{guo2023stackelberg} adapted a leader and follower structure to industrial scenarios, while \cite{yu2025yardstick} combined yardstick competition with Stackelberg pricing to discourage free riding in edge computing, and \cite{chen2026hierarchical} proposed a hierarchical Stackelberg formulation for collaborative learning in wireless edge healthcare networks. Energy aware variants have also been studied, including a game incentive mechanism for energy efficient FL in computing power networks \cite{lin2024game} and a dynamic incentive and reputation mechanism for energy efficient FL in 6G \cite{zhu2023dynamic}. Beyond Stackelberg games, auction based client selection has been explored for online FL \cite{guo2024auction}, non-monopoly market formulations have been analyzed in \cite{na2024nonmonopoly}, tripartite evolutionary game dynamics were exploited in TEG-DI \cite{xu2025tegdi}, and IDFL \cite{xu2026idfl} designed incentives that remain robust in the presence of selfish clients. Closer to the residential IoT context considered in this paper, \cite{cao2024smart} proposed a dynamic contract based incentive approach for FL in smart homes with task preferences. Related coalition based incentive ideas in networking can be traced back to earlier works such as \cite{oualhaj2015coalitional}. Closest to the setting studied here, user incentives have been combined with federated resource consumption forecasting for urban IoT systems \cite{el2026federated}.

Despite this abundant literature, incentive design has received little attention in the specific context of FL-based water consumption forecasting, where participants are resource constrained smart meters and the value of the global model is directly linked to the operational planning of a utility provider. The framework of \cite{el2023federated} and its personalized extension assume that all smart meters participate willingly, an assumption that rarely holds in practice. This paper fills this gap by designing a Stackelberg incentive mechanism tailored to the water metering context and embedding it into the FL-based LSTM forecasting pipeline. The proposed mechanism ties the payment of each smart meter to its contribution to the global accuracy improvement, sustains full participation of profitable smart meters, and thereby improves the accuracy of the FedAvg global model.

\section{System Model and Problem Formulation}
\label{sec:system}

\begin{figure*}[!t]
    \centering
    \includegraphics[width=1\linewidth]{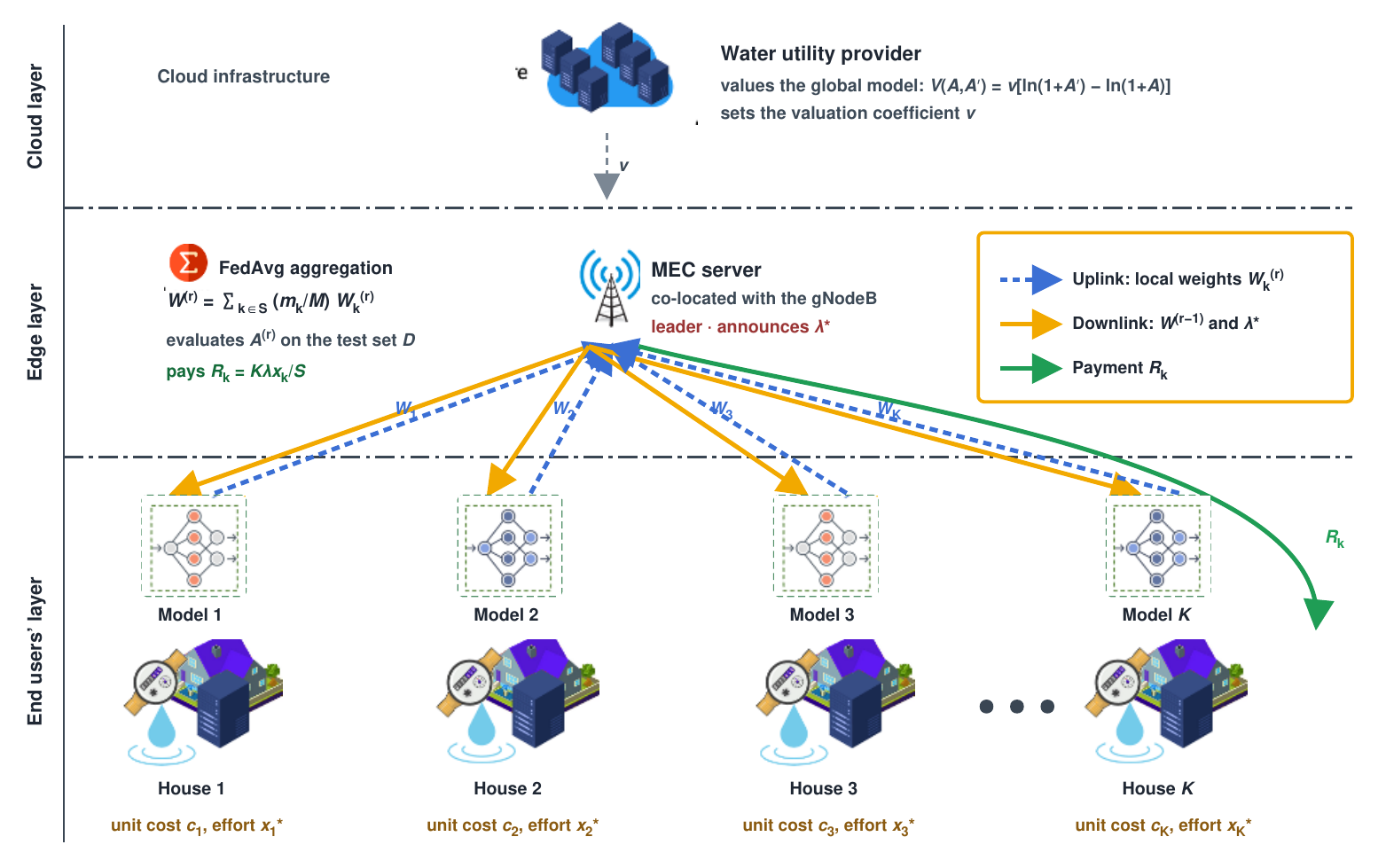}
    \caption{Architecture of the proposed SI-FL framework.}
    \label{fig:sm1}
\end{figure*}

This section describes the architecture on which the incentive mechanism is built. Forecasting is performed by an LSTM that the smart meters train collaboratively, so that consumption records remain on the premises where they are recorded. Aggregation is carried out by a multi-access edge computing server \cite{filali2020multi} operated by the water utility provider, which places the aggregator one hop away from the smart meters and confines the exchanged traffic to the edge domain of the operator. Figure \ref{fig:sm1} summarizes the resulting architecture.

The deployment under study couples a single MEC server, operated by the utility provider, with a population of smart meters gathered in $\mathcal{K} = \{1, 2, \ldots, K\}$. Model parameters are stacked in the vector $W$, and the server owns an initial LSTM predictor $\mathcal{F}(W;\cdot)$; the mapping $\mathcal{F}$ is the one realized by the recurrent network, which condenses a window of recent consumption readings into a single point forecast. Historical water consumption records are held privately by each smart meter $k \in \mathcal{K}$ in a time series dataset $\mathcal{D}_k$ of size $m_k = |\mathcal{D}_k|$, whereas a separate dataset $\mathcal{D}$, reserved for testing only, never leaves the server. Training proceeds in communication rounds indexed by $r \in \{1, 2, \ldots\}$. In round $r$, the server broadcasts the current global parameters $W^{(r-1)}$, each participating smart meter trains locally on $\mathcal{D}_k$ to produce its local parameters $W_k^{(r)}$, and the server aggregates the received updates into the new global parameters $W^{(r)}$.

\subsection{Time series forecasting using LSTM}

The quantity to be predicted is the consumption of a single dwelling over the next day, given the readings of the preceding days. Formally, the forecaster maps a window of the $L$ most recent readings to a scalar prediction of the next one, and it is fitted by minimizing a regression loss over all the windows that can be extracted from the local history. What makes this mapping hard to learn is that a household series carries dependence at several lags at once, a daily rhythm superimposed on a weekly one and on slower seasonal drift, and that the amplitude of these components varies from one subscriber to the next.

We use an LSTM network for this mapping. Its cell state is updated through three multiplicative gates, which decide respectively what part of the incoming window is written into the state, what part of the accumulated state is erased, and what part is exposed to the next layer. Because the state is carried forward additively rather than being repeatedly multiplied by a weight matrix, the gradient does not decay or blow up over long lags, which is the failure mode that prevents plain recurrent units from exploiting a seasonal signal. This property is the reason LSTM and its variants remain the reference architecture for sequence learning on demand series.

Every smart meter fits this architecture to its own history, so that the parameters it returns encode the behaviour of one household rather than that of an average subscriber. The depth and the width of the network, the learning rate and the dropout rate that regularizes it are fixed once by the provider and shipped together with the initial model; the values retained for our experiments are reported in Section \ref{sec:evaluation}.

\subsection{Federated Averaging across smart meters}

Training follows the Federated Averaging protocol \cite{mcmahan2017communication}, whose first large-scale deployment was the next-word prediction model of mobile keyboards \cite{hard2018federated}. Its premises match the metering context closely: the devices that hold the data far outnumber the servers that would otherwise process it, the data are confidential, and the model is small relative to the history it is fitted on. The protocol is also known to tolerate the uneven and non-identically distributed partitions that arise when each device holds the records of a single household.

A round unfolds in three steps. The MEC server pushes the current global parameters to the selected smart meters; each of them performs a number of stochastic gradient steps on its own records; the server then collects the returned parameter vectors and averages them into the next global model. Only these vectors cross the network, and the cycle repeats until the target accuracy is reached. Formally:

\begin{enumerate}

    \item \textbf{Local update}: smart meter $k$ descends the empirical loss $L(W; \mathcal{D}_k)$ of the forecaster over its own records $\mathcal{D}_k$, starting from the parameters it has just received:

    \begin{equation}
        W_{k}^{(r)} = W^{(r-1)} - \eta \nabla L(W^{(r-1)}; \mathcal{D}_k),
    \end{equation}

    where $\nabla L(W^{(r-1)}; \mathcal{D}_k)$ is the gradient of the loss function with respect to the model parameters and $\eta$ is the learning rate.

    \item \textbf{Aggregation}: the returned parameter vectors are combined at the MEC server into a single model, each one weighted by the amount of data it was fitted on:

    \begin{equation}
        W^{(r)} = \sum_{k=1}^{K} \frac{m_k}{M} W_{k}^{(r)},
        \label{eq:fedavg}
    \end{equation}

    with $m_k$ the number of samples held by smart meter $k$ and $M = \sum_{k=1}^{K} m_k$ the size of the pooled training set. Weighting by $m_k$ prevents a device with a short history from having the same influence as one with two years of records.
\end{enumerate}

Two aspects of the protocol are worth making explicit. A smart meter may fail to answer within a round because of a connectivity outage or a momentary lack of computing resources; the sum of Eq. \eqref{eq:fedavg} is then restricted to the vectors actually received and renormalized by the corresponding sample counts, so that a missing device delays convergence without corrupting the aggregate. Where a formal privacy guarantee is required on top of data locality, calibrated noise can be injected into the local vectors before transmission, at a cost in accuracy that the provider trades off against the desired privacy level.

Once a round closes, assessment takes place at the server on the data it kept aside. The test set $\mathcal{D}^{(r)}$ used at round $r$ is obtained by drawing a subset of samples uniformly at random from $\mathcal{D}$. Every element of $\mathcal{D}^{(r)}$ is a couple $(\mathbf{z}_j, y_j)$ in which $\mathbf{z}_j = \left( z_{j-L+1}, \ldots, z_{j} \right) \in \mathbb{R}^{L}$ is the input window formed by the $L$ most recent consumption readings and $y_j > 0$ is the actual consumption observed at the next time step, which plays the role of the ground truth. Given a parameter vector $W$, the LSTM mapping $\mathcal{F}(W; \mathbf{z}_j) \in \mathbb{R}$ returns the one step ahead forecast associated with the window $\mathbf{z}_j$. Forecast accuracies are then computed as follows.

\begin{definition}[Global accuracy and local accuracy]
\label{def:accuracy}
Let $\tau \in (0,1)$ be a relative tolerance fixed by the provider. The forecast accuracy achieved by the global parameters $W^{(r)}$ on the test set of round $r$ is called the global accuracy, denoted by $A^{(r)} \in [0,1]$ and defined as the share of forecasts that fall within the tolerance band of the observed consumption,
\begin{equation}
A^{(r)} = \frac{1}{|\mathcal{D}^{(r)}|}
\left| \left\{ (\mathbf{z}_j, y_j) \in \mathcal{D}^{(r)} :
\frac{\left| \mathcal{F}(W^{(r)}; \mathbf{z}_j) - y_j \right|}{y_j} \leq \tau \right\} \right| .
\label{eq:globalacc}
\end{equation}
A forecast is thus counted as correct when it is close enough to be actionable for network operation. This measure is bounded in $[0,1]$ by construction and monotone in the quality of the model, and, unlike one minus a mean relative percentage error, it is not driven by the rare days on which $y_j$ is close to zero. Evaluating the same quantity on the parameters $W_k^{(r)}$ held by smart meter $k$ yields its local accuracy $a_k^{(r)}$, which follows from Eq. \eqref{eq:globalacc} once $W^{(r)}$ is substituted by $W_k^{(r)}$. To keep the relative error well posed, any sample whose target satisfies $y_j = 0$ is removed from $\mathcal{D}^{(r)}$.
\end{definition}

Every training round has a price on one side and a benefit on the other: the smart meters mobilize computation and energy, which they pay for, whereas the provider ends up with a model whose worth grows as its accuracy improves. We describe both effects through the accuracy increment.

\begin{definition}[Training cost and model valuation]
\label{def:costval}
Let $A$ and $A'$ be two accuracy levels ordered as $A < A'$. We write $C_k(A, A')$ for what smart meter $k$ must spend in order to move its local accuracy from $A$ up to $A'$, and $V(A, A')$ for the additional worth the provider derives when the global accuracy climbs over that same range. The former is taken linear in the accuracy increment; the latter is logarithmic, which reflects the law of diminishing marginal utility:
\begin{equation}
\begin{split}
C_k(A, A') &= c_k \,(A' - A), \\[2pt]
V(A, A') &= \nu \left[ \ln(1 + A') - \ln(1 + A) \right],
\end{split}
\label{eq:costval}
\end{equation}
where $c_k > 0$ is the unit training cost of smart meter $k$, which depends on its computation capability and energy budget, and $\nu > 0$ is a valuation coefficient that depends on the economic value of accurate water demand forecasts for the provider.
\end{definition}

Although $C_k$ is assumed linear for simplicity, the coefficient $c_k$ captures the full unit cost of improving accuracy, and the provider may preselect the $K$ smart meters with the lowest announced costs through an auction if the candidate population is larger. The main notations of the paper are summarized in Table \ref{tab:notations}.

\section{Design and Analysis of the Stackelberg Incentive Mechanism}
\label{sec:game}

\begin{table}[!tb]
\centering
\caption{List of Symbols and Definitions}
\label{tab:notations}
\small\setlength{\tabcolsep}{4pt}
\begin{tabular}{@{}p{1.85cm}p{6.45cm}@{}}
\toprule
\textbf{Symbol} & \textbf{Definition} \\
\midrule
$\mathcal{K}$, $K$ & Set and number of smart meters. \\
$r$ & Index of the communication round. \\
$W^{(r)}$, $W_k^{(r)}$ & Global and local model parameters at round $r$. \\
$\mathcal{D}_k$, $m_k$ & Local dataset of smart meter $k$ and its size. \\
$\mathcal{D}^{(r)}$ & Test dataset of round $r$ at the server. \\
$\mathcal{F}(W;\cdot)$ & LSTM forecasting mapping with parameter vector $W$. \\
$\mathbf{z}_j$, $y_j$ & Input window of the $L$ most recent readings and ground truth value of test sample $j$. \\
$L$ & Length of the input window of the LSTM. \\
$A^{(r)}$ & Global forecast accuracy at round $r$; written $A$ within one round. \\
$a_k$ & Local accuracy goal of smart meter $k$. \\
$x_k$ & Accuracy increment of smart meter $k$, $x_k = a_k - A$. \\
$S$ & Total promised improvement, $S = \sum_{k=1}^{K} x_k$. \\
$c_k$ & Unit training cost of smart meter $k$. \\
$\nu$ & Valuation coefficient of the provider. \\
$\rho$ & Scaling factor linking the average of local accuracies to the global accuracy. \\
$\lambda$ & Reward rate announced by the provider. \\
$R_k$ & Payment received by smart meter $k$. \\
$\Phi$ & Utility of the provider. \\
$\Psi_k$ & Utility of smart meter $k$. \\
$\mathcal{C}$ & Aggregate unit cost, $\mathcal{C} = \sum_{k=1}^{K} c_k$. \\
$\mu$ & Total equilibrium improvement, $\mu = K(K-1)\lambda/\mathcal{C}$. \\
$\eta$ & Learning rate used in the local optimization process. \\
$\Delta$ & Temporal aggregation window of the consumption series. \\
$M$ & Total number of data samples across all smart meters. \\
$\tau$ & Relative tolerance of the accuracy band, Eq. \eqref{eq:globalacc}. \\
$\mathcal{S}$ & Set of cost efficient smart meters retained by the elimination of Remark \ref{rem:participation}. \\
$\delta_{\min}$ & Smallest accuracy increment the server can certify. \\
$\alpha$ & Multiplier of the reward rate, $\lambda = \alpha \lambda^*$. \\
$p_0$ & Voluntary participation probability of the non incentivized baselines. \\
\bottomrule
\end{tabular}
\end{table}

Local training is costly for smart meters, so without compensation their owners either abstain or reduce their effort, which directly harms the FedAvg global model. To stimulate participation, the provider distributes a payment in each round, and the interaction between the provider and the smart meters is modeled as a Stackelberg game. The reward rate formulation adopted here follows the worker incentive model introduced for federated learning at the network edge in \cite{khan2020federated}. We adapt it to the water metering context by expressing the rewards in terms of accuracy improvements, and we complement it with the participation, profitability and stopping conditions established below. In the first stage the provider, acting as the leader, announces the reward rate. In the second stage the smart meters, acting as followers, engage in a non-cooperative game in which each one chooses its local accuracy goal. We first define the payment policy and the utilities, then derive the equilibrium of the whole game.

Since the game is played independently in every round, we focus on an arbitrary round $r$ and drop the round index throughout this section to keep the formulas light. We write $\lambda$ for the reward rate, $a_k$ for the local accuracy goal of smart meter $k$, and $A$ for the global accuracy reached at the end of the previous round. Each smart meter commits to an accuracy improvement, called its accuracy increment and denoted by
\begin{equation}
x_k = a_k - A \geq 0,
\qquad
S = \sum_{i=1}^{K} x_i,
\label{eq:increment}
\end{equation}
where $S$ is the total improvement promised by the population. All the results below are expressed in terms of these increments, which makes the analysis considerably simpler.

\subsection{Payment policy and utility functions}

\begin{definition}[Reward rate and payment policy]
\label{def:payment}
A single scalar, the reward rate $\lambda > 0$, is the lever with which the provider sets the size of the budget handed out to the smart meters. For a profile of increments $(x_1, \ldots, x_K)$, smart meter $k$ receives
\begin{equation}
R_k = K \lambda \, \frac{x_k}{S}.
\label{eq:payment}
\end{equation}
\end{definition}

In words, the provider splits a total budget $K\lambda$ among the smart meters in proportion to their shares of the promised improvement, since $\sum_{k=1}^{K} R_k = K\lambda$. Both parties influence the final payment values: the provider through $\lambda$ and each smart meter through its own increment $x_k$.

What the provider gains is the extra valuation that a more accurate global model carries, and what it gives up is the budget transferred to the smart meters. Communication expenditures do not vary across the strategies considered here, so leaving them out of the analysis changes nothing in the solution. Because the accuracy goals average to $A + S/K$, applying Definition \ref{def:costval} yields the utilities below.

\begin{definition}[Utility of the provider]
\label{def:serverutility}
The utility of the provider is
\begin{equation}
\Phi(\lambda, x_1, \ldots, x_K)
= \nu \ln\!\left( \frac{1 + \rho\left(A + S/K\right)}{1 + A} \right) - K \lambda,
\label{eq:serverutility}
\end{equation}
where $\rho > 0$ is a constant capturing the relationship between the average of the local accuracy goals and the global accuracy obtained after aggregation, so that $\rho\left(A + S/K\right)$ is the global accuracy anticipated for the current round. Setting $\rho = 1$, as in the experiments of Section \ref{sec:evaluation}, recovers exactly the valuation $V$ of Definition \ref{def:costval}.
\end{definition}

\begin{definition}[Utility of a smart meter]
\label{def:meterutility}
The utility of smart meter $k$ is its payment minus its training cost:
\begin{equation}
\Psi_k(\lambda, x_k, x_{-k})
= K \lambda \, \frac{x_k}{S} - c_k \, x_k,
\label{eq:meterutility}
\end{equation}
where $x_{-k}$ denotes the increments of all smart meters except $k$.
\end{definition}

\begin{remark}
The utilities are computed at the beginning of each round, before local training takes place. At this moment the realized global accuracy is unknown, which is why the average of the goals, $A + S/K$, is used as its estimate in Eq. \eqref{eq:serverutility}. Similarly, $x_k$ is an improvement that smart meter $k$ commits to reach through its training effort, not a value already measured with Definition \ref{def:accuracy}. It is therefore a strategic variable fully controlled by smart meter $k$.
\end{remark}

Every actor being self-interested, the payment policy is the outcome of a two-level optimization problem:
\begin{align}
\text{Provider side:} \quad & \max_{\lambda} \; \Phi(\lambda, x_1, \ldots, x_K), \label{eq:leaderpb} \\
\text{Smart meter side:} \quad & \max_{x_k} \; \Psi_k(\lambda, x_k, x_{-k}), \quad \forall k \in \mathcal{K}. \label{eq:followerpb}
\end{align}
The provider dominates the interaction since it announces $\lambda$ first, while the smart meters respond by selecting their increments and compete with each other for the shared budget. This hierarchical structure is naturally captured by a Stackelberg game in which the provider is the leader and the smart meters are the followers, and we denote by $(\lambda^*, x_k^*)$ the equilibrium solution.

\subsection{Equilibrium of the followers}

We first solve the followers game to determine the increment of each smart meter. According to Eq. \eqref{eq:payment}, it can capture a larger share of the budget by promising a larger improvement, but this also raises its training cost, and all of them face the same trade-off simultaneously, which creates a non-cooperative game among them. Recall that $\mathcal{C} = \sum_{k=1}^{K} c_k$ denotes the aggregate unit cost.

\begin{definition}[Nash equilibrium]
The increments $(x_1^*, \ldots, x_K^*)$ form a Nash equilibrium of the followers game if for any smart meter $k$ and any alternative increment $x_k$,
\begin{equation}
\Psi_k(\lambda, x_k^*, x_{-k}^*) \geq \Psi_k(\lambda, x_k, x_{-k}^*).
\end{equation}
\end{definition}

\begin{theorem}
\label{thm:nash}
For a given reward rate $\lambda$, the increments
\begin{equation}
x_k^* = \mu \left( 1 - \frac{(K-1)\, c_k}{\mathcal{C}} \right),
\qquad \text{with} \quad
\mu = \frac{K(K-1)\,\lambda}{\mathcal{C}},
\label{eq:nash}
\end{equation}
form a Nash equilibrium of the followers game, the corresponding accuracy goals being $a_k^* = A + x_k^*$ before the truncation of Remark \ref{rem:feasibility}. The total equilibrium improvement is $S^* = \mu$. This equilibrium is also the best response of the followers to the announced reward rate.
\end{theorem}

\begin{proof}
The first and second derivatives of Eq. \eqref{eq:meterutility} with respect to $x_k$ are
\begin{equation}
\frac{\partial \Psi_k}{\partial x_k} = K \lambda \, \frac{S - x_k}{S^2} - c_k,
\qquad
\frac{\partial^2 \Psi_k}{\partial x_k^2} = - \, 2 K \lambda \, \frac{S - x_k}{S^3} < 0,
\end{equation}
so $\Psi_k$ is strictly concave in $x_k$ and the first order condition characterizes the unique best response of each smart meter. Setting $\partial \Psi_k / \partial x_k = 0$ for all $k$ and summing the resulting $K$ equations yields
\begin{equation}
K \lambda \, \frac{(K-1) S}{S^2} = \mathcal{C}
\quad \Longrightarrow \quad
S = \frac{K(K-1)\,\lambda}{\mathcal{C}} = \mu.
\label{eq:sumx}
\end{equation}
Substituting $S = \mu$ back into the first order condition of smart meter $k$ gives
\begin{equation}
\begin{split}
K \lambda \left( \mu - x_k \right) &= c_k \, \mu^2 \\[2pt]
\Longrightarrow \quad x_k^* = \mu - \frac{c_k \, \mu^2}{K \lambda}
&= \mu \left( 1 - \frac{(K-1)\, c_k}{\mathcal{C}} \right),
\end{split}
\end{equation}
where the last equality follows from $\mu / (K\lambda) = (K-1)/\mathcal{C}$. Since this profile solves the first order conditions of all smart meters simultaneously and each $\Psi_k$ is strictly concave in its own variable, no smart meter can improve its utility by a unilateral deviation, so the profile is a Nash equilibrium. Finally, because the smart meters observe $\lambda$ before choosing their increments, the same profile constitutes their best response to the reward rate announced by the provider.
\end{proof}

\begin{remark}
\label{rem:feasibility}
The increments of Eq. \eqref{eq:nash} solve an unconstrained first order condition and are therefore expressed on the same scale as the reward rate, without reference to the upper bound of the accuracy range. Since an accuracy goal must remain a valid accuracy, the goal effectively announced by smart meter $k$ is truncated to the feasible range,
\begin{equation}
a_k^* = \min\left(A + x_k^*,\; 1\right),
\label{eq:cap}
\end{equation}
and the same truncation is applied in the implementation of Algorithm \ref{alg:mechanism}. The truncation is monotone in $x_k^*$, so it preserves the ordering of the smart meters induced by their unit costs and leaves the comparison between reward rate policies unchanged.
\end{remark}

\begin{remark}
\label{rem:participation}
Eq. \eqref{eq:nash} shows that smart meter $k$ exerts a positive effort if and only if $c_k < \mathcal{C}/(K-1)$, that is, if its unit cost is not too far above the average cost of the population. A smart meter whose cost exceeds this threshold sets its increment to zero and drops out of the round, in which case the equilibrium is recomputed over the remaining smart meters. The mechanism is therefore naturally selective and only retains cost efficient smart meters.
\end{remark}

Substituting $x_k^*$ and $S^* = \mu$ into Eq. \eqref{eq:meterutility}, the equilibrium utility of smart meter $k$ takes the compact form
\begin{equation}
\Psi_k^* = K \lambda \left( 1 - \frac{(K-1)\, c_k}{\mathcal{C}} \right)^{2} \geq 0,
\label{eq:psistar}
\end{equation}
so every participating smart meter obtains a non-negative utility at equilibrium, which guarantees individual rationality of the mechanism, and cost efficient smart meters earn strictly more than expensive ones.

\subsection{Optimal reward rate of the leader}

As the leader, the provider selects the reward rate that maximizes its own utility, anticipating the equilibrium response of the smart meters derived in Theorem \ref{thm:nash}.

\begin{theorem}
\label{thm:leader}
The optimal reward rate announced by the provider is
\begin{equation}
\lambda^* = \frac{\nu}{K} - \frac{\left(1 + \rho A\right) \mathcal{C}}{(K-1)\,\rho}.
\label{eq:lambdastar}
\end{equation}
\end{theorem}

\begin{proof}
By Theorem \ref{thm:nash}, the total equilibrium improvement is $S^* = \mu = K(K-1)\lambda/\mathcal{C}$. Substituting $S^*$ into Eq. \eqref{eq:serverutility}, the provider utility becomes a function of $\lambda$ alone:
\begin{equation}
\Phi(\lambda)
= \nu \ln\!\left( \frac{ 1 + \rho A + (K-1)\,\rho\,\lambda / \mathcal{C} }{ 1 + A } \right) - K \lambda.
\label{eq:phi_lambda}
\end{equation}
Let $g(\lambda) = 1 + \rho A + (K-1)\rho\lambda/\mathcal{C}$ denote the argument of the logarithm in the numerator. Then
\begin{equation}
\frac{\partial \Phi}{\partial \lambda}
= \frac{\nu\,(K-1)\,\rho}{\mathcal{C}\, g(\lambda)} - K,
\qquad
\frac{\partial^2 \Phi}{\partial \lambda^2}
= - \, \frac{\nu\,(K-1)^2 \rho^2}{\mathcal{C}^2\, g(\lambda)^2} < 0,
\end{equation}
so $\Phi$ is strictly concave in $\lambda$ and admits a unique global maximizer given by the first order condition $g(\lambda) = \nu (K-1) \rho / (K \mathcal{C})$, which yields Eq. \eqref{eq:lambdastar}.
\end{proof}

Substituting $\lambda^*$ into Eq. \eqref{eq:phi_lambda}, the provider participates profitably in the round whenever $\Phi(\lambda^*) \geq 0$, that is,
\begin{equation}
\nu \ln\!\left( \frac{ 1 + \rho A + (K-1)\,\rho\,\lambda^* / \mathcal{C} }{ 1 + A } \right) \; \geq \; K \lambda^*.
\label{eq:feasibility}
\end{equation}
Eq. \eqref{eq:lambdastar} exhibits two structural properties. First, the optimal reward rate decreases with the aggregate cost $\mathcal{C}$, so a population of efficient smart meters is cheaper to incentivize. Second, it decreases as the accumulated accuracy $A$ grows, so the mechanism automatically reduces the payments as the model matures and stops paying when the marginal valuation of additional accuracy no longer covers the training costs, providing a natural stopping rule for the training process.

Algorithm \ref{alg:mechanism} turns the results derived above into an operational procedure. The pair $\left( \lambda^*, x_k^* \right)$ is evaluated at Step 3 by direct substitution into Eqs. \eqref{eq:lambdastar} and \eqref{eq:nash}, and Steps 4 to 7 act as feasibility guards that rule out any configuration leaving the provider, or one of the smart meters, with a negative utility. Because every equilibrium expression is available in closed form, the mechanism adds a per-round overhead that does not grow with time and stays negligible next to local training. Under this mechanism, the provider achieves its optimal utility, while every cost efficient smart meter is stimulated to train at its best effort in every round. Full and stable participation increases the number of aggregated updates and their quality, which directly benefits the accuracy of the FedAvg global model obtained with Eq. \eqref{eq:fedavg}.

\begin{algorithm}
\caption{SI-FL -- Stackelberg Incentivized Federated Learning\label{alg:mechanism}}
\For{each round $r = 1, 2, \ldots$}{
The provider sends $W^{(r-1)}$ and $A = A^{(r-1)}$ to all smart meters\;
Determine the optimal solution $\left( \lambda^*, x_k^* \right)$ with Eqs. \eqref{eq:lambdastar} and \eqref{eq:nash}\;
\If{the utility of the provider $< 0$}{
End the whole game\;
}
\If{any smart meter's utility $< 0$ or its increment $x_k^* \leq 0$}{
It quits from this round and Goto Step 3\;
}
All participating smart meters train the LSTM model up to their accuracy goals $a_k^*$ given by Eq. \eqref{eq:cap} and submit the results\;
The provider aggregates the updates with Eq. \eqref{eq:fedavg}, evaluates the accuracies with Eq. \eqref{eq:globalacc}, and determines the payments according to Eq. \eqref{eq:payment}\;
}
\end{algorithm}

\section{Performance Evaluation and Experimental Results}
\label{sec:evaluation}

This section evaluates the proposed SI-FL mechanism on a real smart water metering deployment. We first describe the data and the experimental setup, then report the equilibrium of the game, the participation it induces, and finally the forecasting performance of the resulting global model against three federated baselines.

\subsection{Dataset and preprocessing}
\label{subsec:data}

We use the Smart Water Meter Consumption Time Series dataset of the city of Alicante, Spain \cite{alicante2023watermeter}, which records hourly consumption for $1{,}099$ residential clients, the same dataset as in the study of heterogeneous federated learning reported in \cite{elhanjri2024coalition}. Starting from the set of active clients, we retain the smart meters that have at least two years of records, a daily zero rate below $5\%$ and a daily coefficient of variation in $[0.10, 0.35]$. The last condition discards households whose consumption regime is too erratic to be forecast from its own past, typically dwellings with intermittent occupancy, for which no forecaster, federated or centralized, can be expected to perform. Among the remaining pool we select the $K = 30$ smart meters with the highest mean consumption.

Household consumption sampled hourly is sparse and strongly zero inflated, so the series are aggregated into non-overlapping windows of $\Delta$ hours,
\begin{equation}
y^{(\Delta)}_{j} = \sum_{t = (j-1)\Delta+1}^{\min(j\Delta,\,T_z)} z_t ,
\qquad j = 1, \ldots, \lfloor T_z/\Delta \rfloor ,
\label{eq:aggregation}
\end{equation}
with $\Delta = 72$~h, $T_z$ being the length of the raw hourly series. Table \ref{tab:dataset} reports the effect of this aggregation: the share of zero readings drops from $29.4\%$ to $0.06\%$. The choice of $\Delta$ is dictated by predictability: once a $28$-day rolling mean is removed, the residual autocorrelation of the daily series lies between $-0.02$ and $+0.04$ at every lag and the day of the week explains only $6\%$ of the residual variance, whereas the $72$-hour series retains an autocorrelation between $+0.32$ and $+0.39$ at lags one to three.

\begin{table}[!tb]
\centering
\caption{Effect of the temporal aggregation of Eq. \eqref{eq:aggregation} on the $K = 30$ selected smart meters.}
\label{tab:dataset}
\footnotesize\setlength{\tabcolsep}{4pt}
\begin{tabular}{@{}lccc@{}}
\toprule
\textbf{Resolution} & \textbf{Samples} & \textbf{Zero rate} & \textbf{Mean cons.} \\
                    & \textbf{per year} & \textbf{(\%)}     & \textbf{(L)} \\
\midrule
Hourly (original) & 8{,}760 & 29.38 & 16.4 \\
24-hour           & 365     & 0.42  & 393.3 \\
72-hour (used)    & 121     & 0.06  & 1179.9 \\
\bottomrule
\end{tabular}
\end{table}

Each series is scaled to $[0,1]$ with a min-max transform whose statistics are fitted on the training part only, which brings the $K$ heterogeneous smart meters onto a common range while leaving the consumption level of each household to be learned by the model rather than injected by the transform. The series are then converted into the supervised one-step-ahead form of Section \ref{sec:system} with sliding look-back windows of length $L = 12$ and split chronologically into $80\%$ training and $20\%$ test, which yields $220$ training and $58$ test windows per smart meter, hence $M = 6{,}600$ training samples. The retained cohort remains heterogeneous: the mean consumption spans a factor of $1.9$ across smart meters and the within-meter coefficient of variation has a median of $0.30$.

\subsection{Accuracy measure}
\label{subsec:metric}

The global accuracy $A^{(r)}$ of round $r$ is the tolerance band measure of
Definition \ref{def:accuracy}, evaluated on the server test set $\mathcal{D}^{(r)}$
with $\tau = 0.30$. A tolerance band is the accuracy notion used operationally by
utilities: a forecast is counted as correct when it is close enough to be
actionable for network operation. It is bounded in $[0,1]$ by construction, it is
monotone in the quality of the model, and, unlike a mean relative error, it has no
floor, so a model that has not yet learned the consumption level of the smart meters
scores close to zero. The local accuracy $a_k^{(r)}$ is defined by the same
expression applied to the local parameters $W_k^{(r)}$ on the held out data of
smart meter $k$.

\begin{figure*}[!t]
\centering
\includegraphics[width=1\linewidth]{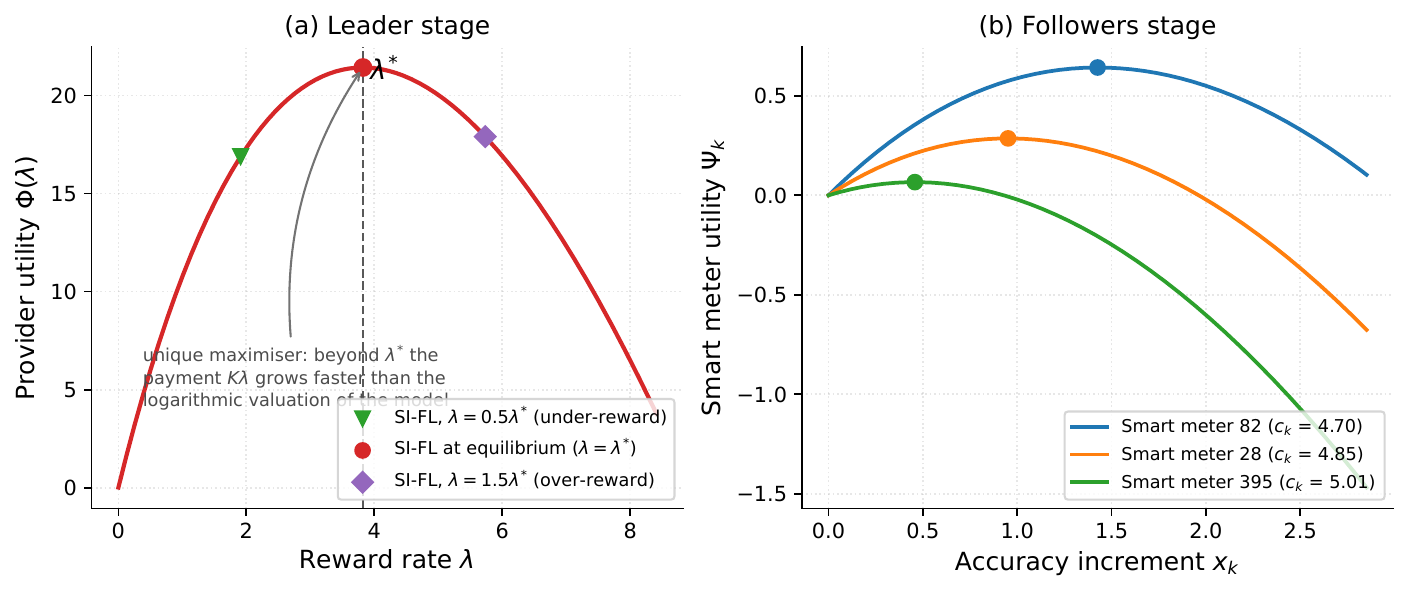}
\caption{Equilibrium of the Stackelberg game. (a) Provider utility against the reward rate. (b) Utility of three smart meters against their own increment, the others playing their equilibrium increments; circles mark the Nash increments $x_k^*$.}
\label{fig:utilities}
\end{figure*}

\subsection{Experimental setup and baselines}
\label{subsec:setup}

Every smart meter trains the same LSTM forecaster, with two recurrent layers of $32$ and $16$ units, a dense read-out of $8$ units with ReLU activation, and a linear autoregressive connection from the look-back window to the output, optimized with Adam on the mean squared error. The federated protocol runs for $T = 50$ communication rounds and each participating smart meter trains for at most $E_{\max} = 5$ local epochs per round, stopping earlier once its local accuracy reaches the goal $a_k^*$ prescribed by Theorem \ref{thm:nash} and Eq. \eqref{eq:cap}. Table \ref{tab:hyperparams} summarizes the complete configuration.

The unit training costs are drawn once from $c_k \sim \mathcal{N}(5, 0.20^2)$, the dispersion corresponding to a fleet of comparable metering hardware. Applying the elimination of Remark \ref{rem:participation} retains $|\mathcal{S}| = 22$ cost-efficient smart meters out of $K = 30$, with aggregate cost $\mathcal{C} = 108.2$. The valuation coefficient is calibrated to $\nu = 223.4$ and the scaling factor set to $\rho = 1$. A smart meter is retained in a round when its certified increment satisfies $x_k^* \geq \delta_{\min} = 0.04$, the smallest improvement the server can resolve on $\mathcal{D}^{(r)}$.

We compare three reward-rate policies $\lambda = \alpha \lambda^*$ with $\alpha \in \{0.5, 1, 1.5\}$ against three federated baselines that operate without any incentive, so that in each round a smart meter takes part on a voluntary basis with probability $p_0 = 0.20$. All six configurations, incentivized or not, run the same cap of $E_{\max} = 5$ local epochs per participating smart meter, so that the baselines differ from one another only in their local rule, and from the incentivized protocol only in the size of the participating population. The first baseline is FedAvg \cite{mcmahan2017communication}, which performs plain local training followed by the weighted averaging of Eq. \eqref{eq:fedavg}. The second is FedProx \cite{li2020federated}, which augments the local objective with the proximal term $\tfrac{\mu_{\mathrm{p}}}{2}\|W - W^{(r-1)}\|^2$, with $\mu_{\mathrm{p}} = 0.05$, in order to limit client drift under heterogeneity. The third is Per-FedAvg \cite{fallah2020personalized, reguieg2023comparative}, a first-order meta-learning update in which the gradient is evaluated one inner step ahead, so that the shared model is a good initialization for local adaptation. All six configurations share the same architecture, optimizer, learning rate, local epoch budget, round budget, test set and accuracy measure, and every one of them is evaluated on the shared model $W^{(r)}$, so that the differences are attributable to the incentive mechanism and to the local rule alone.

\begin{table}[!tb]
\centering
\caption{Configuration of the experiments.}
\label{tab:hyperparams}
\footnotesize\setlength{\tabcolsep}{3pt}
\begin{tabular}{@{}p{4.95cm}p{3.35cm}@{}}
\toprule
\textbf{Parameter} & \textbf{Value} \\
\midrule
\multicolumn{2}{@{}l}{\textit{Data}} \\
\quad Aggregation window $\Delta$ & 72 h \\
\quad Look-back window length $L$ & 12 \\
\quad Train/test split & 80\% / 20\% \\
\quad Windows per smart meter (train / test) & 220 / 58 \\
\addlinespace[2pt]
\multicolumn{2}{@{}l}{\textit{LSTM model}} \\
\quad LSTM layers (units) & 2 (32, 16) \\
\quad Read-out & Dense $16\!\to\!8\!\to\!1$, AR skip \\
\quad Optimizer & Adam \\
\quad Local learning rate $\eta$ & $1 \times 10^{-5}$ \\
\quad Batch size / loss & 64 / MSE \\
\addlinespace[2pt]
\multicolumn{2}{@{}l}{\textit{Federated protocol}} \\
\quad Smart meters $K$ & 30 \\
\quad Communication rounds $T$ & 50 \\
\quad Local epochs $E_{\max}$ & 5 \\
\addlinespace[2pt]
\multicolumn{2}{@{}l}{\textit{Incentive mechanism}} \\
\quad Unit costs $c_k$ & $\mathcal{N}(5, 0.20^2)$ \\
\quad Cost-efficient smart meters $|\mathcal{S}|$ & 22 \\
\quad Aggregate cost $\mathcal{C}$ & 108.2 \\
\quad Valuation coefficient $\nu$ & 223.4 \\
\quad Scaling factor $\rho$ & 1.0 \\
\quad Certification threshold $\delta_{\min}$ & 0.04 \\
\addlinespace[2pt]
\multicolumn{2}{@{}l}{\textit{Baselines}} \\
\quad Voluntary participation $p_0$ & 0.20 \\
\quad Local epochs $E_{\max}$ & 5 \\
\quad FedProx coefficient $\mu_{\mathrm{p}}$ & 0.05 \\
\quad Per-FedAvg inner step & $10^{-3}$ \\
\addlinespace[2pt]
\multicolumn{2}{@{}l}{\textit{Evaluation}} \\
\quad Tolerance band $\tau$ & 0.30 \\
\quad Server test set $|\mathcal{D}^{(r)}|$ & 1{,}740 windows \\
\bottomrule
\end{tabular}
\end{table}

\subsection{Equilibrium of the Stackelberg game}
\label{subsec:equilibrium}

Figure \ref{fig:utilities} illustrates the closed-form solution of Section \ref{sec:game}. For the followers, the utility $\Psi_k$ of Eq. \eqref{eq:meterutility} is plotted as a function of the increment $x_k$ of a given smart meter while the others play their equilibrium increments. Each curve is strictly concave and admits a unique maximizer, which coincides with the value $x_k^*$ of Eq. \eqref{eq:nash} marked by a circle. The plot makes two properties of the mechanism directly readable. First, the utility becomes negative beyond a certain effort: the payment $K\lambda x_k / S$ is concave in $x_k$ whereas the training cost $c_k x_k$ is linear, so a smart meter that over-commits pays more than it earns. This is what makes the best response unique and deters strategic over-bidding. Second, the ordering of the curves follows the ordering of the costs, and the cheapest smart meter obtains the highest equilibrium utility, in agreement with Eq. \eqref{eq:psistar}.

On the leader side, the provider utility $\Phi(\lambda)$ of Eq. \eqref{eq:phi_lambda} is strictly concave and reaches a unique maximum at the reward rate $\lambda^*$ of Theorem \ref{thm:leader}. The interpretation is transparent: the total payment $K\lambda$ grows linearly with the reward rate whereas the valuation of the model grows logarithmically, so beyond $\lambda^*$ each additional monetary unit spent buys less model value than it costs.

\subsection{Participation and contribution profile}
\label{subsec:participation}

\begin{figure}[!tb]
\centering
\includegraphics[width=1\linewidth]{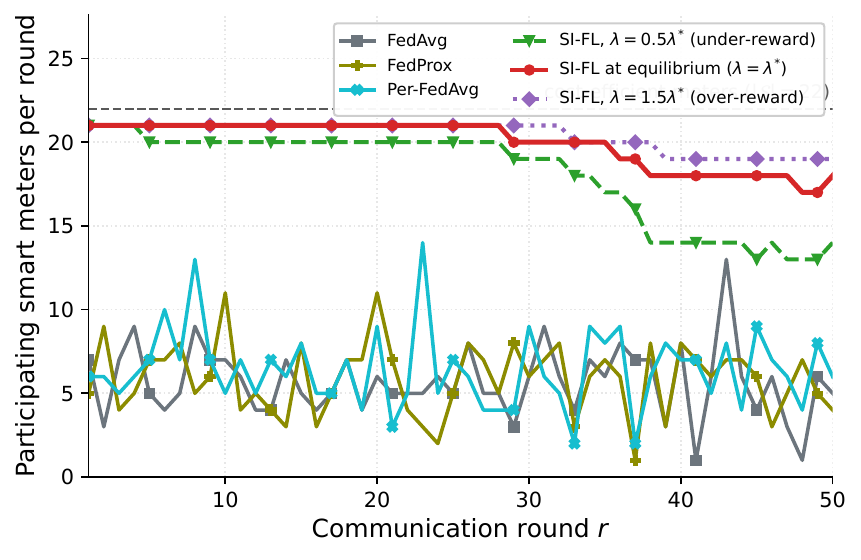}
\caption{Participating smart meters per communication round. The dashed line marks the $|\mathcal{S}| = 22$ cost-efficient smart meters of Remark \ref{rem:participation}.}
\label{fig:participation}
\end{figure}

Figure \ref{fig:participation} reports the number of smart meters that effectively train and submit an update in each round. Without payment, participation fluctuates around $6$ smart meters out of $30$, that is, the small share of households that accept to contribute for free, and the three baselines are statistically equivalent in this respect since they share the same participation model and differ only by the random draw of each round. At the equilibrium reward rate, participation rises to $20.0$ smart meters per round, close to the ceiling of $|\mathcal{S}| = 22$ cost-efficient smart meters set by Remark \ref{rem:participation}, a threefold increase over the baselines. Under-rewarding is visible: at $\lambda = 0.5\lambda^*$ the increments of the smart meters closest to the cost threshold fall below the certification level $\delta_{\min}$ and participation settles at $18.1$. Over-rewarding brings almost nothing: at $\lambda = 1.5\lambda^*$ participation reaches $20.4$ smart meters, that is, less than half an additional participant for a $50\%$ larger budget.

The slow decrease shared by the incentivized curves is a property of the mechanism, not an artefact. By Eq. \eqref{eq:lambdastar}, $\lambda^*$ decreases as the accumulated accuracy $A$ grows, so the equilibrium increments shrink and the smart meters whose commitment falls below $\delta_{\min}$ progressively leave the round. The mechanism therefore reduces its own spending as the model matures, which provides the natural stopping rule discussed in Section \ref{sec:game}.

\begin{figure}[!tb]
\centering
\includegraphics[width=1\linewidth]{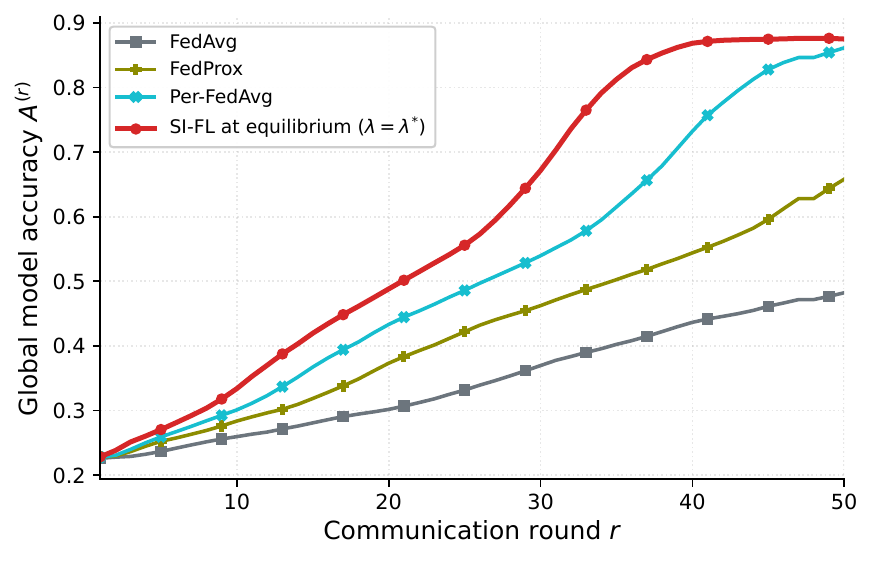}
\caption{Global model accuracy per communication round, measured with the tolerance band of Eq. \eqref{eq:globalacc} on the server test set. Only the equilibrium reward rate is drawn; the three policies are reported in Table \ref{tab:results}.}
\label{fig:accuracy}
\end{figure}

\begin{figure*}[!t]
\centering
\includegraphics[width=1\linewidth]{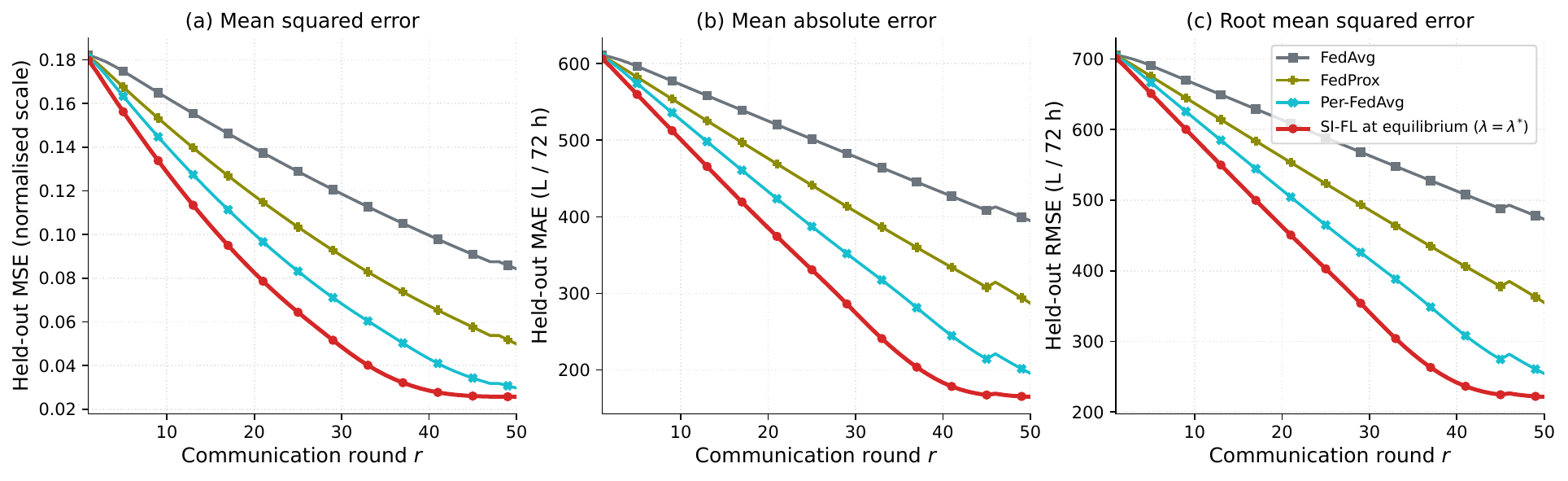}
\caption{Held-out forecast error per communication round: (a) mean squared error on the normalized scale, (b) mean absolute error in litres per $72$~h window, (c) root mean squared error. Only the equilibrium reward rate is drawn, as in Figure \ref{fig:accuracy}.}
\label{fig:errors}
\end{figure*}

\subsection{Global model accuracy}
\label{subsec:accuracy}

Figure \ref{fig:accuracy} shows the global accuracy $A^{(r)}$ of Eq. \eqref{eq:globalacc} along the communication rounds. All configurations start from the same randomly initialized model, at $23\%$. The incentivized protocol rises steeply, reaches $80\%$ at round $35$ and then plateaus, averaging $87.5\%$ over the last ten rounds. The baselines, which train on about six voluntary smart meters per round instead of twenty, separate according to their local rule and are still climbing when the round budget is exhausted: Per-FedAvg reaches $80\%$ only at round $44$ and averages $82.4\%$ over the last ten rounds, against $60.8\%$ for FedProx and $46.4\%$ for FedAvg. All the figures quoted below are averages over the same last ten rounds, which is why they sit slightly under the end-of-run values read on Figure \ref{fig:accuracy} for the baselines, whose curves have not yet flattened. Since the three reward-rate policies produce indistinguishable learning curves, for legibility only the equilibrium is drawn here and in Figure \ref{fig:errors}; the three of them are reported in Table \ref{tab:results}.

The ordering is informative in itself. A proximal regularization of the local objective and a meta-learning initialization both help, the latter markedly so, but neither compensates for the scarcity of the aggregated updates: at an identical local budget of five epochs, the best baseline still ends five percentage points below the incentivized protocol and reaches a usable accuracy nine rounds later. What limits the global model in this regime is the number of smart meters that agree to train at all, which is exactly the quantity the incentive mechanism controls.

The operating point is also free of over-fitting. Measured with the same tolerance band on the training windows, the shared model of the equilibrium policy scores $91.5\%$ against $87.5\%$ on the held-out set, a gap of $4.0$ percentage points, and its held-out accuracy plateaus without ever turning down, its slope over the last ten rounds being $+0.02$ percentage point per round. The baselines show gaps of $1.5$ percentage points or less and their held-out accuracy is still rising at round $50$, at $+0.5$, $+1.4$ and $+1.2$ points per round for FedAvg, FedProx and Per-FedAvg respectively, so they are, if anything, still under-trained at the end of the round budget rather than over-fitted.

\subsection{Forecast error of the global model}
\label{subsec:errors}

Figure \ref{fig:errors} reports the three error measures tracked along the rounds, and Table \ref{tab:results} gives their values averaged over the last ten rounds together with the economic quantities of the mechanism. The three criteria agree and reproduce the same ordering. At the equilibrium reward rate the mean absolute error settles at $168.2$~L per $72$-hour window, against $212.1$~L for Per-FedAvg, $304.1$~L for FedProx and $406.2$~L for FedAvg, that is, a reduction of $21\%$ against the best baseline and of $59\%$ against FedAvg. The root mean squared error falls from $272.4$ to $225.3$~L and the mean squared error on the normalized scale from $0.0341$ to $0.0262$.

\begin{table*}[!t]
\centering
\caption{Performance over the last ten communication rounds. $E$ is the number of local epochs per round; accuracy is the tolerance band of Eq. \eqref{eq:globalacc}, reported as mean $\pm$ standard deviation. MAE and RMSE are in litres per $72$-hour window, MSE on the normalized scale. Participation, provider utility $\Phi$ and payment $\sum_k R_k$ are averaged over the whole run.}
\label{tab:results}
\footnotesize\setlength{\tabcolsep}{5pt}
\begin{tabular}{@{}lcccccccc@{}}
\toprule
\textbf{Method} & \textbf{$E$} & \textbf{Part.} & \textbf{Accuracy} & \textbf{MAE} & \textbf{RMSE} & \textbf{MSE} & \textbf{$\Phi$} & \textbf{Payment} \\
\midrule
FedAvg     & 5 & 5.7 & $46.38 \pm 1.57$ \% & 406.2 & 485.6 & 0.0901 & -- & 0.0 \\
FedProx    & 5 & 5.9 & $60.78 \pm 4.22$ \% & 304.1 & 373.6 & 0.0566 & -- & 0.0 \\
Per-FedAvg & 5 & 6.4 & $82.44 \pm 3.74$ \% & 212.1 & 272.4 & 0.0341 & -- & 0.0 \\
\addlinespace[2pt]
SI-FL, $\lambda = 0.5\lambda^*$  & 5 & 18.1 & $87.44 \pm 0.18$ \% & 168.1 & 225.1 & 0.0262 & 6.20 & 22.5 \\
SI-FL, $\lambda = \lambda^*$     & 5 & 20.0 & $87.45 \pm 0.15$ \% & 168.2 & 225.3 & 0.0262 & 7.93 & 44.9 \\
SI-FL, $\lambda = 1.5\lambda^*$  & 5 & 20.4 & $87.48 \pm 0.16$ \% & 168.7 & 225.9 & 0.0263 & 6.53 & 67.4 \\
\bottomrule
\end{tabular}
\end{table*}

\subsection{Optimality of the equilibrium reward rate}
\label{subsec:optimality}

Table \ref{tab:results} shows that the three incentivized policies reach statistically indistinguishable accuracies, within $0.05$ percentage points of one another, that is, well inside their own round-to-round fluctuation of about $\pm 0.2$ points. The learning outcome alone therefore cannot discriminate between them, and the argument for $\lambda^*$ is economic.

Table \ref{tab:results} settles the question on economic grounds. Averaged over the training run, the provider utility reaches $7.93$ at $\lambda^*$ against $6.20$ at $0.5\lambda^*$ and $6.53$ at $1.5\lambda^*$, and this ordering holds in every single round, not only at the accuracy level used to draw Figure \ref{fig:utilities}, so the optimality of Theorem \ref{thm:leader} is preserved along the whole training trajectory. The counterpart in monetary terms is equally clear: over-rewarding distributes $67.4$ monetary units per round against $44.9$ at the equilibrium, a $50\%$ larger budget for a model of identical quality, while under-rewarding saves budget at the price of a smaller participating population and a slower convergence. The equilibrium reward rate is therefore the right operating point: it does not buy a better model than a larger rate, it buys the same model at the lowest cost to the provider. Both quantities also decrease with the rounds, which is the spending self-regulation already visible on participation.

\subsection{Validity and discussion of the results}
\label{subsec:discussion}

The experiments support three conclusions. First, the incentive mechanism is what makes federated training viable on this deployment: without payment only six smart meters out of $30$ contribute per round and the shared model reaches between $46\%$ and $82\%$ accuracy over the last ten of the fifty rounds, depending on the local rule, without having converged, whereas at the equilibrium reward rate $20$ smart meters participate, the model crosses $80\%$ accuracy at round $35$ and converges to $87.5\%$, with a mean absolute error reduced by $21\%$ against the best baseline. Second, the gain is only partly a matter of aggregation: at the same local budget of five epochs, FedProx and Per-FedAvg do improve on FedAvg, by $14$ and $36$ percentage points respectively, but they remain below the incentivized protocol because the population that trains is three times smaller. Third, the equilibrium reward rate is the right operating point, not because it produces a better model than a larger rate, but because it produces the same model for a third less budget, and this optimality holds in every round of training.

The study carries two limitations. The utilities of Eqs. \eqref{eq:serverutility} and \eqref{eq:meterutility} are evaluated at the beginning of the round from the announced accuracy goals, as noted in the remark following Definition \ref{def:meterutility}; the accuracy actually realized after aggregation is lower than the average goal, so the provider utility measured ex post is smaller than its ex ante value. Designing a payment contingent on the realized improvement rather than on the announced one is a natural extension. Moreover, the mechanism is selective by construction: the condition $c_k < \mathcal{C}/(K-1)$ of Remark \ref{rem:participation} retains only $22$ of the $30$ registered smart meters for the cost distribution considered here, which protects the provider from paying inefficient smart meters but also indicates that the mechanism is best suited to fleets whose training costs are of comparable magnitude.

\section{Conclusion}
\label{sec:conclusion}

This paper addressed the participation problem that arises when short-term water consumption forecasting is delegated to a heterogeneous population of smart meters. We coupled FL-based LSTM training with a Stackelberg incentive mechanism linking the water utility provider to the smart meters it depends on. The provider, acting as the leader, announces a reward rate that controls the payment budget of each round, while the smart meters, acting as followers, select the local accuracy goals that maximize their utilities through a non-cooperative game. We derived in closed form the Nash equilibrium of the smart meters and the optimal reward rate of the provider, established participation and profitability conditions, and embedded the resulting mechanism into the FedAvg training loop with constant per-round overhead.

Our analysis showed that the mechanism guarantees non-negative utilities for all parties and, under heterogeneous unit training costs, retains the cost efficient smart meters. On a real smart metering deployment it raises per-round participation from six to twenty smart meters out of thirty, which increases the number and the quality of the updates aggregated by FedAvg and brings the global model to $87.5\%$ accuracy, five percentage points above the best uncompensated baseline. The mechanism also provides the provider with a natural stopping rule, since the optimal reward rate vanishes when the marginal value of additional accuracy no longer covers the training costs.

Future work will tie the payment to the accuracy improvement measured after aggregation rather than to the increment announced by the smart meter, and will extend the mechanism to privately known training costs. Coupling the incentive layer with coalition formation among similar households \cite{hanjri2026opinion} is a further direction.

\section*{Acknowledgements}
This work is supported by the Alkhawarizmi AI Project (grant number:
Alkhawarizmi/2020/34).

\section*{Data availability}
The study uses the publicly available Smart Water Meter Consumption Time
Series dataset of the city of Alicante, Spain, distributed by the Hellenic
Data Service and cited in the reference list.

\bibliographystyle{elsarticle-num}
\bibliography{els-bibliography}

\end{document}